\pdfoutput=1
\documentclass[10pt,twocolumn,a4paper]{article}

\usepackage[utf8]{inputenc}
\usepackage[T1]{fontenc}
\usepackage{times}
\usepackage[margin=1.7cm,columnsep=0.6cm]{geometry}
\usepackage{amsmath,amssymb,amsfonts}
\usepackage{booktabs}
\usepackage{graphicx}
\usepackage{microtype}
\usepackage{xcolor}
\usepackage{caption}
\usepackage[numbers,super,sort&compress]{natbib}
\usepackage{url}
\usepackage[hidelinks]{hyperref}

\title{Engineering Markov Blankets for Clinical Triage: Triadic Active Inference Analysis of Interactive Scheduling Artifacts}
\author{%
  Cumhur Erkut\\
  \small Architecture, Design and Media Technology\\
  \small Aalborg University\\
  \small \texttt{cer@create.aau.dk}\\
  \small \href{https://orcid.org/0000-0003-0750-1919}{ORCID: 0000-0003-0750-1919}
  \and
  Daniel Zielasko\\
  \small Department of Engineering Technology and Didactics\\
  \small Technical University of Denmark\\
  \small \texttt{danzi@dtu.dk}\\
  \small \href{https://orcid.org/0000-0003-3451-4977}{ORCID: 0000-0003-3451-4977}
}
\date{}

\begin{document}

\maketitle

\begin{abstract}
Interactive decision-support systems in safety-critical domains such as Emergency Department (ED) triage are usually evaluated through aggregate throughput metrics. In this paper, we formulate a general computational interaction model for auditing interactive scheduling artifacts as an asymmetric triadic Active Inference system. We couple a Designer (policy architect), an Artifact (triage scheduling interface), and Users (four parallel clinician archetypes) under the DAU framework across interlocked Markov blankets. Grounded in active inference, our framework formalizes interface calibration as sensory likelihood precision and quantifies mutual predictability via the bidirectional Synchronization Index (\(\text{SI}\)), Variational Free Energy (VFE), and Expected Free Energy (EFE) decomposed into epistemic and pragmatic components. We instantiate and evaluate the model on an anonymized corpus of \(N = 29\) interactive ED scheduling artifacts, contrasting the strongest calibrated implementation against the weakest misaligned implementation. Across 30 stochastic surge seeds (\(24\) patients, \(2\) treatment rooms), the strongest implementation reduces critical high-priority transfers by nearly 11 times, while sustaining \(20\text{--}23\%\) higher Synchronization Index across all clinician profiles. On the other hand, the weakest increases equity distress by a factor of three, and doubles cognitive overload. A systematic blanket-noise sweep demonstrates a generalizablne, monotonic relationship between interface likelihood noise, synchronization collapse, and operator precision rigidity.
\end{abstract}


\section{Introduction}
\label{sec:intro}

Computational Interaction aims to formulate mathematically grounded, implementable models that explain how humans, interactive artifacts, and task environments co-evolve in closed loops \cite{oulasvirta2018computational,oulasvirta2022computational}. In safety-critical domains, notably Emergency Department (ED) triage and patient-flow scheduling, interactive software artifacts mediate clinical attention, shape perceived fairness, and redistribute cognitive load across heterogeneous operators. Yet both engineering education and clinical software evaluation still rely on static, outcome-only Key Performance Indicators (KPIs) such as aggregate completion rate and mean waiting time.

Static KPIs conceal two structural failure modes that are invisible without a formal model of the interaction loop. First, \textbf{statistical survivorship bias} arises whenever patients who exceed waiting deadlines are transferred out of the local queue and excluded from mean waiting-time calculations: a First-Come, First-Served (FCFS) scheduler can appear faster 
than a life-preserving Priority scheduler 
because it may fail to treat urgent patients in time. Second, \textbf{interface-level misalignment}, such as an unwired scheduling toggle, an unrefreshed build, or an opaque UI lacking an active-mode indicator creates a divergence between what the designer intended, what the artifact enacts, and what the clinical operator believes is happening. In classical human-factors terms, such opacity drives automation misuse, disuse, and cognitive breakdown \cite{parasuraman1997humans}.

To formalize and quantify these dynamics, we build upon two theoretical frameworks: discrete-state \textbf{Active Inference} for engineering \cite{namjoshi2026active,parr2022active,friston2017active} and the \textbf{Designer--Artifact--User (DAU)} triadic synchronization model \cite{possati2026design,possati2026entropy}. Rather than treating an interactive scheduling tool as a passive system evaluated post hoc, DAU models design it as the engineering of statistical boundaries (\textbf{Markov blankets}) across nested timescales \cite{beck2025blanket,kirchhoff2018markov}. The designer's slow-timescale posteriors become the artifact's priors, while the artifact mediates fast-timescale predictive alignment with diverse users whose precision, stress reactivity, and clinical preferences differ sharply.

We make three contributions to Computational Interaction:

\noindent\textbf{1. Formal Triadic Interaction Model:} We specify a 10-state discrete POMDP Active Inference architecture coupling a Hospital Policy Designer, an ED Triage Artifact, and four parallel clinician archetypes (\textbf{Throughput-Focused}, \textbf{Equity-Sensitive}, \textbf{Overloaded}, and \textbf{Experienced}), incorporating Variational Free Energy (VFE), Expected Free Energy (EFE) epistemic--pragmatic decomposition, Dirichlet habit learning, artifact belief-entropy self-monitoring, and bidirectional Synchronization Index (\(\text{SI}\)). Our model extends dyadic models of \citet{Murray-Smith-2025-Activ}.

\noindent\textbf{2. Empirical Grounding in an Artifact Corpus:} We audit 29 anonymized student-built interactive ED scheduling simulators and port the strongest calibrated artifact (\textbf{Artifact A}: multi-mode Bounded Aging with transparent UI) and the weakest misaligned artifact (\textbf{Artifact B}: unwired FCFS fallback with opaque UI and inconsistent deadlines) into the same closed-loop DAU harness, alongside a novel Active Inference (EFE) triage policy.

\noindent\textbf{3. Generalizable Quantitative Principles:} Through 30-seed stochastic surge experiments and a parametric blanket-noise sweep (\(A_{\text{noise}} \in [0.00, 0.36]\)), we establish how interface likelihood precision governs both clinical viability and operator-profile synchronization, providing an open-source, reproducible software toolkit for offline interaction analysis.

\section{Background and Related Work}
\label{sec:background}

\subsection{Computational Interaction}
\label{sec:compint}

Computational Interaction frames interactive behavior as the emergent outcome of agents optimizing objectives under cognitive and environmental constraints \cite{oulasvirta2018computational}. Computational rationality models users as bounded optimal controllers who adapt policies to the statistical structure of an interface \cite{oulasvirta2022computational}. Recent work has begun adopting Active Inference as a unifying Bayesian control-theoretic foundation for interactive loops, capturing both goal-directed exploitation and uncertainty-reducing exploration within a single objective \cite{Murray-Smith-2025-Activ}. However, existing computational interaction models typically treat the \textbf{user--interface dyad} in isolation, omitting the \textbf{designer} whose architectural choices, preference encodings, and implementation fidelity parameterize the artifact's behavior over slower timescales.

\subsection{Discrete-State Active Inference}
\label{sec:aif}

Following \citet{namjoshi2026active} and \citet{parr2022active}, a discrete-state Active Inference agent maintains a generative model \(\mathcal{M} = (A, B, C, D)\) over hidden states \(s \in \{1,\dots,N_s\}\), observations \(o \in \{1,\dots,N_o\}\), and policies \(\pi \in \{1,\dots,N_\pi\}\), where \(A_{ij} = P(o=i \mid s=j)\) is the likelihood mapping, \(B(\pi)_{ij} = P(s_{t+1}=i \mid s_t=j, \pi)\) is the policy-conditioned transition matrix, \(C \in \mathbb{R}^{N_o}\) encodes log-prior preferences over observations, and \(D\) is the initial state prior.

Because exact Bayesian model evidence \(p(o)\) is generally intractable, perception minimizes \textbf{Variational Free Energy} (VFE, \(\mathcal{F}\)), an upper bound on sensory surprisal \(-\ln p(o)\). In its Complexity--Accuracy (C-form) decomposition \cite{namjoshi2026active}:

 \begin{equation}
    \mathcal{F}(q, o_t) = \underbrace{D_{\text{KL}}\!\left[q(s_t) \,\|\, p(s_t)\right]}_{\text{Complexity}} -
    \underbrace{\mathbb{E}_{q(s_t)}\!\left[\ln p(o_t \mid s_t)\right]}_{\text{Accuracy}},
    \end{equation}where the first term Complexity penalizes deviation of the approximate posterior \(q(s_t)\) from the prior \(p(s_t)\) and the second term Accuracy rewards how well the model \(p(o_t \mid s_t)\) explains observations \(o_t\).

Under precision-weighted Bayesian filtering with sensory precision \(\beta > 0\), posterior beliefs update as:
\begin{equation}
q(s_t) = \sigma\!\left(\ln q(s_{t-1}) + \beta \ln A_{o_t, :}\right),
\label{eq:infer}
\end{equation}
where \(\sigma(\cdot)\) denotes the softmax operator. Action selection evaluates candidate policies \(\pi\) using \textbf{Expected Free Energy} (EFE, \(G(\pi)\)) \cite{friston2017active,namjoshi2026active}. Adopting the utility-maximizing sign convention used in DAU (where higher, less negative \(G(\pi)\) indicates better policy alignment), each policy predicts \(q(s_{t+1}\mid\pi) = B(\pi) q(s_t)\) and \(q(o_{t+1}\mid\pi) = A\,q(s_{t+1}\mid\pi)\), decomposing into:
\begin{equation}
G(\pi) = \underbrace{-H\!\left(q(o_{t+1} \mid \pi)\right)}_{\text{Epistemic (ambiguity reduction)}} + \underbrace{\mathbb{E}_{q(o_{t+1} \mid \pi)}[C]}_{\text{Pragmatic (viability)}}.
\label{eq:efe}
\end{equation}
Policy probabilities combine EFE scaled by inverse temperature (policy precision) \(\gamma > 0\) with a learned Dirichlet habit prior 
\(\alpha \in \mathbb{R}_+^{N_\pi}\) \cite{namjoshi2026active}:
\begin{equation}
q(\pi) = \sigma\!\left(\gamma G(\pi) + \ln \text{norm}(\alpha)\right), \quad \alpha_{t+1} = \alpha_t + \eta\, q(\pi),
\label{eq:policy}
\end{equation}
where \(\eta\) is the learning rate, and the overal update rule reflects an active learning approach where \(\alpha\) adapts based on observed policies after normalization. The Dirichlet prior regularizes the policy updates, encouraging exploration or exploitation depending on \(\alpha\)'s values.
\subsection{Designer--Artifact--User (DAU)}
\label{sec:dau}

Possati \cite{possati2026design} extends Active Inference to technology design via the \textbf{Designer--Artifact--User (DAU)} triad. Every interactive system partitions internal states (\(I\)), external states (\(E\)), and blanket states (sensory (\(S\)) and active (\(A\))), satisfying conditional independence \(I \perp E \mid (S, A)\) \cite{kirchhoff2018markov}.
Inverting Beck and Ramstead's \cite{beck2025blanket} blanket-detection algorithm into \textbf{blanket engineering}, Possati argues that design consists of constructing the inferential conditions under which a target boundary becomes a stable dynamical attractor across two nested loops: \textbf{outer synchronization} (slow-timescale alignment where designer posteriors become artifact priors) and \textbf{inner synchronization} (fast-timescale alignment between artifact cues and user actions).

Possati's clinical synchronization research \cite{possati2026entropy} demonstrates that breakdowns in human--artifact coupling exhibit thresholded, saturating dynamics culminating in \textbf{precision rigidity} (an inflexible, high-stress failure regime). Bidirectional alignment across the artifact--user blanket is captured by the \textbf{Synchronization Index} (\(\text{SI}\)):
\begin{align}
S_{\mathcal{A} \to \mathcal{U}} &= -\ln P_{\mathcal{A}}(o_{\mathcal{A}} \mid q_{\mathcal{A}}), \\
S_{\mathcal{U} \to \mathcal{A}} &= -\ln P_{\mathcal{U}}(o_{\mathcal{U}} \mid q_{\mathcal{U}}), \\
\text{SI} &= \exp\!\left(-\tfrac{1}{2}\left(S_{\mathcal{A} \to \mathcal{U}} + S_{\mathcal{U} \to \mathcal{A}}\right)\right) \in (0, 1],
\label{eq:si}
\end{align} 
where Eq.(5) quantifies the surprise of the artifact’s output to the user, Eq.(6) the surprise of the user’s actions to the artifact, high \(\text{SI}\) indicates mutual predictability whereas falling \(\text{SI}\) signals rising bidirectional surprisal and impending cognitive breakdown or tool abandonment.

\begin{figure*}[tb]
\centering
\includegraphics[width=\textwidth]{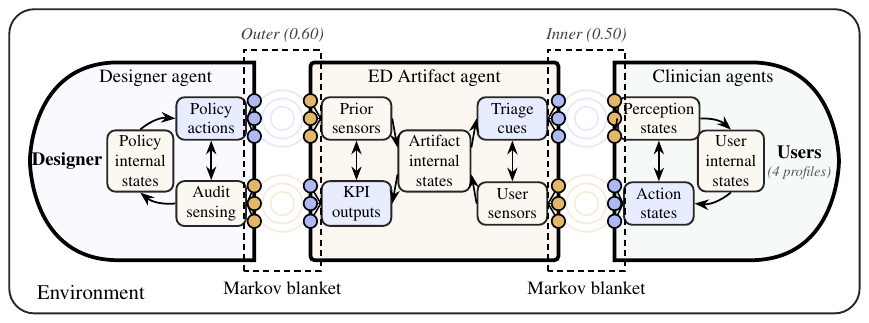}
\caption{\label{fig:arch}Triadic Markov blanket architecture of ED--DAU. Slow-timescale Designer posteriors bias Artifact priors (coupling \(0.60\)), while the ED Artifact mediates fast-timescale clinical cues and queue rankings to four parallel clinician profiles (coupling \(0.50\)). Calibrated (\(A_{\text{noise}} = 0.05\)) versus misaligned (\(A_{\text{noise}} = 0.24\)) blankets directly modulate bidirectional Synchronization Index (\(\text{SI}\)), VFE, and EFE.}
\end{figure*}

\section{Formal Model: ED--DAU}
\label{sec:model}

We instantiate the DAU triad for Emergency Department triage in \textbf{ED--DAU}, extending DAU to clinical scheduling. Figure~\ref{fig:arch} depicts the triad embedded within a shared \textbf{Environment} (outer frame), which represents the discrete-event Emergency Department patient stream, treatment room capacity, and stochastic arrival dynamics. Rather than interacting directly, the three Active Inference agents communicate exclusively across two nested \textbf{Markov blankets}: an \textbf{Outer Markov blanket} (coupling weight \(0.60\)) mediating slow-timescale governance between the Designer and the ED Artifact, and an \textbf{Inner Markov blanket} (coupling weight \(0.50\)) mediating fast-timescale clinical interaction between the ED Artifact and the Clinician Users. Within each agent shell, internal states are conditionally independent of external states given their local sensory and active boundary boxes, with circular boundary nodes marking active outputs (blue) and sensory inputs (amber).

\subsection{Agents}
\label{sec:agents}

Designer Agent (\(\mathcal{D}\)) models the hospital policy architect or software engineer who specifies triage objectives, deadline tolerances, and interface governance over \(N_s = 10\) hidden states, \(N_\pi = 6\) policy actions, and \(N_o = 6\) audit observations. Its three diagrammatic components operate as a slow-timescale governance loop:
    \begin{itemize}
      \item \textbf{Policy internal states:} Posterior beliefs
        \(q_{\mathcal{D}}(s_t)\) over the hospital's operational regime,
        spanning throughput-oriented states (e.g., \texttt{THROUGHPUT\_MAX},
        \texttt{METRIC\_GAMING}) and safety-oriented states (e.g.,
        \texttt{BOUNDED\_AGING}, \texttt{VIABILITY\_ALIGNED}).
      \item \textbf{Policy actions:} Active states emitting high-level
        scheduling and interface mandates across the Outer Markov blanket
        (e.g., pairing \texttt{AGING\_SAFE}, \texttt{PRIORITY}, or
        \texttt{THROUGHPUT} strategies with low- or high-friction UI
        governance).
      \item \textbf{Audit sensing:} Sensory states receiving aggregated
        episode-level performance feedback (success rates, High-priority
        transfers, clinician overrides, and safety audit flags) from the
        Artifact to update \(q_{\mathcal{D}}(s_t)\).
    \end{itemize}

\noindent Artifact Agent (\(\mathcal{A}\)) represents the triage scheduling software and user interface. Operating over \(N_s = 10\) hidden states, \(N_\pi = 12\) policies (3 alert cadences \(\times\) 4 scheduling rules), and \(N_o = 8\) observations, it functions as a dual-interface mediator whose five internal and boundary boxes bridge both Markov blankets:
    \begin{itemize}
      \item \textbf{Prior sensors:} Left-hand sensory states on the Outer
        Markov blanket that translate the Designer's policy actions into
        enacted scheduling priors and configuration constraints inside the
        simulator.
      \item \textbf{KPI outputs:} Left-hand active states reporting clinical
        outcomes (completion rates, waiting times, and transfer counts) back
        to the Designer's audit sensors.
      \item \textbf{Artifact internal states:} Posterior beliefs
        \(q_{\mathcal{A}}(s_t)\) tracking the simulator's operational mode
        and transparency regime, ranging from opaque or overloaded modes
        (\texttt{ALARM\_FLOOD}, \texttt{OPAQUE\_PRIORITY},
        \texttt{TRANSFER\_BLIND}) to calibrated modes
        (\texttt{BOUNDED\_AGING\_MODE}, \texttt{ADAPTIVE\_EFE\_TRIAGE},
        \texttt{TRANSITIONAL\_GUIDE}). Self-monitoring evaluates the belief
        entropy \(H(q_{\mathcal{A}}(s_t))\) to detect degraded tracking.
      \item \textbf{Triage cues:} Right-hand active states on the Inner
        Markov blanket that expose queue rankings, active scheduler mode
        indicators, and deadline alerts to clinicians. Interface calibration
        (\(A_{\text{noise}}\) and \(\text{opacity\_bias}\)) directly governs
        the fidelity of these cues.
      \item \textbf{User sensors:} Right-hand sensory states observing
        clinician compliance, verification checks, mode switches, or manual
        overrides, closing the fast-timescale inner loop.
    \end{itemize}

\begin{table*}[hptb]
\caption{\label{tab:profiles}Four parallel clinician operator profiles instantiated in ED--DAU. Distinct preference vectors \(C\), initial priors \(D\), and precision annealing schedules \(\gamma_{\text{init}} \to \gamma_{\text{final}}\) expose profile-specific vulnerability to misaligned blankets.}
\centering
\begin{tabular}{lcp{5.2cm}p{5.2cm}}
\toprule
Profile & \(\gamma_{\text{init}} \to \gamma_{\text{final}}\) & Primary Preference (\(C\)) & Structural Vulnerability \\
\midrule
\textbf{Throughput} & \(0.8 \to 6.0\) & Patient saves (\(+2.5\)), manageable workload (\(+2.0\)) & Survivorship bias; blind auto-accept \\
\textbf{Equity} & \(0.5 \to 5.0\) & Fair queue order (\(+3.0\)), zero starvation (\(-3.0\)) & Equity distress under static Priority \\
\textbf{Overloaded} & \(0.3 \to 3.5\) & Calm cues (\(+2.2\)), workload relief (\(+3.2\), \(-3.5\)) & Alarm flood \(\to\) Precision Rigidity (state 8) \\
\textbf{Experienced} & \(1.2 \to 7.0\) & High trust sync (\(+3.0\)), zero opacity (\(-3.2\)) & Critical override / Tool Abandonment (state 9) \\
\bottomrule
\end{tabular}
\end{table*}

    \paragraph{Clinician User Agents (\(\mathcal{U}_{1..4}\)).}
    To avoid masking differential vulnerability under a single average user,
    the right shell instantiates four parallel clinician profiles
    (\textbf{Throughput}, \textbf{Equity}, \textbf{Overloaded}, and
    \textbf{Experienced}; Table~\ref{tab:profiles}) experiencing the exact
    same patient stream and Artifact outputs. Each profile maintains
    \(N_s = 10\) cognitive states, \(N_\pi = 8\) clinical actions, and
    \(N_o = 10\) interface observations, annealing its policy precision
    \(\gamma\) and updating Dirichlet habit priors \(\alpha\) across three
    components:
    \begin{itemize}
      \item \textbf{Perception states:} Sensory states on the Inner Markov
        blanket registering the Artifact's triage cues, alarm cadence,
        perceived fairness, and queue transparency under likelihood tensor
        \(A_{\text{noisy}}\).
      \item \textbf{User internal states:} Posterior beliefs
        \(q_{\mathcal{U}}(s_t)\) capturing the clinician's cognitive and
        trust state, from synchronized engagement (\texttt{CALIBRATED\_FLOW},
        \texttt{FOCUSED\_VIGILANT}) through strain
        (\texttt{COGNITIVE\_OVERLOAD}, \texttt{EQUITY\_DISTRESS}) to failure
        regimes (\texttt{PRECISION\_RIGIDITY}, \texttt{TOOL\_ABANDONMENT}).
      \item \textbf{Action states:} Active states executing clinical
        decisions (\texttt{FOLLOW\_REC}, \texttt{VERIFY\_DEADLINE},
        \texttt{SWITCH\_TO\_AGING}, or \texttt{MANUAL\_TRIAGE}) that feed
        back to the Artifact's user sensors and determine bidirectional
        predictive synchronization (\(\text{SI}\)).
    \end{itemize}

\subsection{Markov Blankets}
\label{sec:blankets}

A central contribution of our model is interface calibration directly on the likelihood tensor \(A\). For any agent in cohort \(k\), the effective sensory likelihood is softened by a blanket noise parameter \(A_{\text{noise}} \in [0, 0.5]\):
\begin{equation}
A_{\text{noisy}} = \left(1 - A_{\text{noise}}\right) A + \frac{A_{\text{noise}}}{N_o}.
\label{eq:anoise}
\end{equation}

In a \textbf{calibrated blanket} (\(A_{\text{noise}} = 0.05\), \(\text{opacity\_bias} = 0.0\)), UI cues faithfully reflect the active scheduling logic, keeping \(A_{\text{noisy}}\) sharp and sensory precision high. In a \textbf{misaligned blanket} (\(A_{\text{noise}} = 0.24\), \(\text{opacity\_bias} = 0.35\)), unreflected backend behavior and missing mode indicators flatten \(A_{\text{noisy}}\) toward uniformity and bias artifact transitions toward opaque states (\texttt{ALARM\_FLOOD}, \texttt{OPAQUE\_PRIORITY}, \texttt{TRANSFER\_BLIND}). Simultaneously, the artifact monitors its own belief entropy \(H(q_{\mathcal{A}}(s_t)) = -\sum_i q_{\mathcal{A}}(s_i)\ln q_{\mathcal{A}}(s_i)\) relative to \(H_{\max} = \ln 10 \approx 2.303\), flagging degraded tracking when \(H / H_{\max} > 0.45\) (Possati's self-monitoring principle \cite{possati2026design}).




\section{Empirical Corpus}
\label{sec:corpus}

To ground ED--DAU in realistic engineering variance, 
we audited an anonymized cohort of \(N = 29\) individual student software submissions. Each submission implemented the core triage logic inside a shared ASP.NET Core discrete-event simulator operating in 1-minute steps: (1) complete finished treatments, (2) admit arriving patients, (3) transfer waiting patients whose waiting time strictly exceeds their deadline (\(t - t_{\text{arr}} > W_{\max}\)), and (4) assign free treatment rooms via a pluggable scheduler. All 29 artifacts implemented baseline \texttt{FCFS} and \texttt{Priority} scheduling plus in some cases, an individual extension.

\subsection{Contrasting Artifacts}
\label{sec:artifacts}

From the \(N = 29\) corpus, we selected the two boundary artifacts representing the extremes of implementation fidelity and interface transparency:

\noindent\textbf{Artifact A (Best-Performing, Calibrated):} Implements a bug-free multi-mode scheduler (\texttt{FCFS}, \texttt{Priority}, and \texttt{Bounded Aging}) exposed through a live UI dropdown.
Under Bounded Aging, each waiting patient's effective priority increments by \(+1\) per \(5\text{ min}\) waited, capped at \(3\):
\begin{equation}
p_{\text{eff}}(i, t) = \min\!\left(3,\; p_i + \left\lfloor \frac{t - t_{\text{arr},i}}{5} \right\rfloor\right),
\label{eq:aging}
\end{equation}
while patients arriving with original High priority (\(p_i = 3\)) retain strict precedence over aged Low/Medium patients. This prevents Low-priority starvation without jeopardizing critical deadlines.

\noindent\textbf{Artifact B (Worst-Performing, Misaligned):} Exhibits a classic \textbf{deferred-synchronization failure}. Although Priority scheduling was written as a separate method, an unwired dispatch / rebuild defect caused the interface to silently execute \texttt{ArrivalTime} FCFS during reported Priority evaluation (yielding identical \(75.0\%\) success and \(2\) High-priority transfers), with no active-mode indicator in the UI. Furthermore, its modified 12-patient scenario assigned inconsistent deadlines (\(W_{\max} = 10\text{ min}\) for two newly added High-priority patients vs.\ \(4\text{ min}\) for baseline High-priority patients).

\noindent\textbf{Active Inference (EFE) Triage Policy (Extension):} To test whether viability-set preferences improve surge resilience, we add an EFE-inspired triage score ranking waiting patients by expected deadline-breach risk (pragmatic), starvation uncertainty (epistemic), and treatment-duration tie-breaking:
\begin{align}
\text{Score}(i, t) &= 3.0\, p_i\, e^{-0.55\,\text{slack}_i} + 0.6\, p_i \nonumber \\
                   &\quad + 0.18\,\frac{w_i}{W_{\max,i}} - 0.04\, d_i,
\label{eq:efe_ed}
\end{align}
where \(w_i = t - t_{\text{arr},i}\), \(\text{slack}_i = \max(0, W_{\max,i} - w_i)\), and \(d_i\) is treatment duration.

\section{Experiments and Results}
\label{sec:results}

All experiments were executed with fixed random seeds (\(N = 30\) independent seeds, \(T = 200\) DAU timesteps per seed, world noise \(p_{\text{stoch}} = 0.15\), \(\gamma_{\mathcal{D}} = 2.0\), \(\gamma_{\mathcal{A}} = 2.5\), \(2\) treatment rooms).

\subsection{Clinical Benchmarks}
\label{sec:clinical}

Table~\ref{tab:clinical} reports clinical performance on both the deterministic 8-patient baseline preset and a 24-patient stochastic surge averaged over 30 seeds (\(35\%\) High, \(30\%\) Medium, \(35\%\) Low; \(W_{\max} \in \{4, 10, 18\}\text{ min}\); treatment durations \(3\text{--}7\text{ min}\)).

\begin{table*}[htbp]
\caption{\label{tab:clinical}Clinical ED triage benchmarks (2 treatment rooms) on the deterministic 8-patient preset and the 24-patient stochastic surge (\(N = 30\) seeds, mean \(\pm\) SD). Survivorship bias causes FCFS and Artifact B to report lower treated mean waits despite transferring \(5.70\) High-priority patients per surge.}
\centering
\begin{tabular}{lcccccc}
\toprule
Policy & \shortstack{8-pt\\[-1pt] SR (\%)} & \shortstack{8-pt\\[-1pt] High Tr.} & \shortstack{8-pt\\[-1pt] Wait (m)} & \shortstack{Surge\\[-1pt] SR (\%)} & \shortstack{Surge\\[-1pt] High Tr.} & \shortstack{Surge\\[-1pt] Wait (m)} \\
\midrule
FCFS (Baseline) & 75.0 & 2 & 3.17 & \(74.44 \pm 7.20\) & \(5.70 \pm 1.68\) & \(4.64 \pm 0.99\) \\
Priority (FIFO) & 100.0 & 0 & 4.00 & \(80.13 \pm 8.38\) & \(0.67 \pm 0.79\) & \(4.54 \pm 1.21\) \\
Bounded Aging (\textbf{A}) & 100.0 & 0 & 4.00 & \(79.17 \pm 7.97\) & \textbf{0.53 \(\pm\) 0.72} & \(5.38 \pm 1.16\) \\
Active Inference (EFE) & 100.0 & 0 & 4.00 & \textbf{81.53 \(\pm\) 9.10} & \(1.07 \pm 0.96\) & \(5.47 \pm 1.18\) \\
Unwired FCFS (\textbf{B}) & 75.0 & 2 & 3.17 & \(74.44 \pm 7.20\) & \(5.70 \pm 1.68\) & \(4.64 \pm 0.99\) \\
\bottomrule
\end{tabular}
\end{table*}

We highlight three results here. First, on the 8-patient preset, Priority, Bounded Aging, and EFE are indistinguishable (\(100\%\) success, \(0\) transfers, \(4.00\text{ min}\) wait), confirming why short educational presets conceal algorithmic differences. Second, under the 24-patient surge, \textbf{Bounded Aging (Artifact A)} achieves the lowest critical transfer rate (\(0.53 \pm 0.72\) High-priority transfers per episode; a \(10.8\times\) reduction relative to Artifact B's \(5.70 \pm 1.68\)), while \textbf{Active Inference (EFE)} maximizes overall completion rate (\(81.53\% \pm 9.10\%\)) by balancing deadline urgency against treatment duration. Third, survivorship bias persists under surge load: Artifact B's apparent wait-time advantage (\(4.64\text{ min}\) vs.\ \(5.38\text{ min}\)) is entirely an artifact of transferring nearly six urgent patients out of the denominator.

\begin{figure*}[ptbh]
\centering
\includegraphics[width=\textwidth]{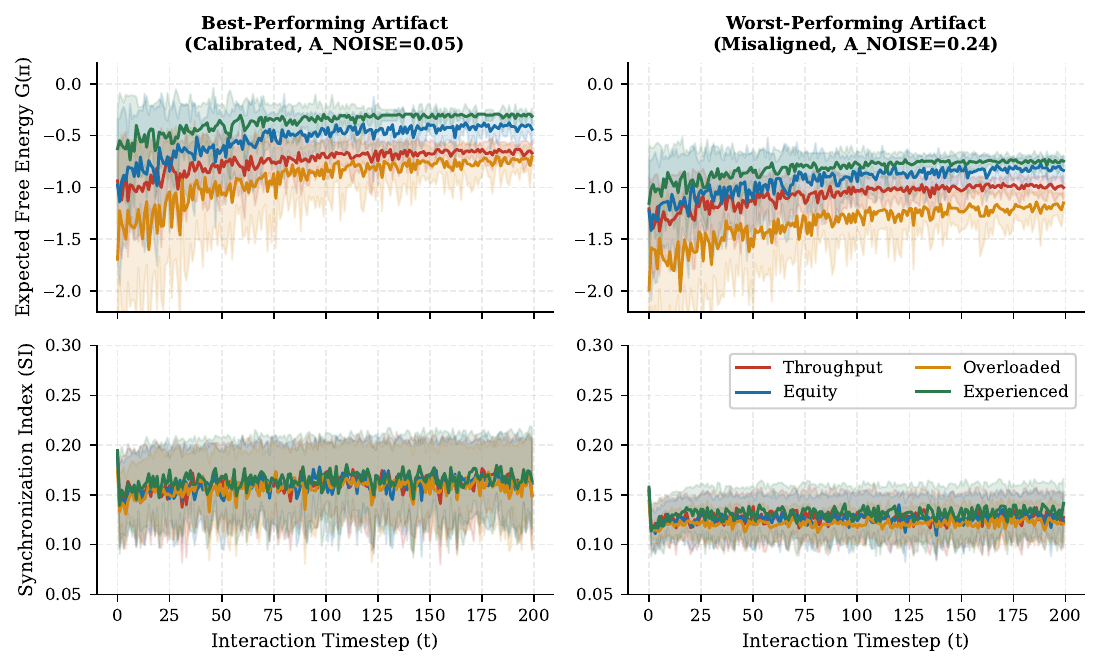}
\caption{\label{fig:traj}30-seed Mean \(\pm\) 1 SD trajectories of Clinician Expected Free Energy \(G(\pi)\) (top) and Bidirectional Synchronization Index \(\text{SI}\) (bottom) for Best Calibrated Artifact A (left) vs.\ Worst Misaligned Artifact B (right). Blanket misalignment shifts every profile downward by \(\approx 0.33\text{--}0.44\) EFE nats and reduces \(\text{SI}\) by \(20\text{--}23\%\).}
\end{figure*}

\begin{figure*}[tbhp]
\centering
\includegraphics[width=\textwidth]{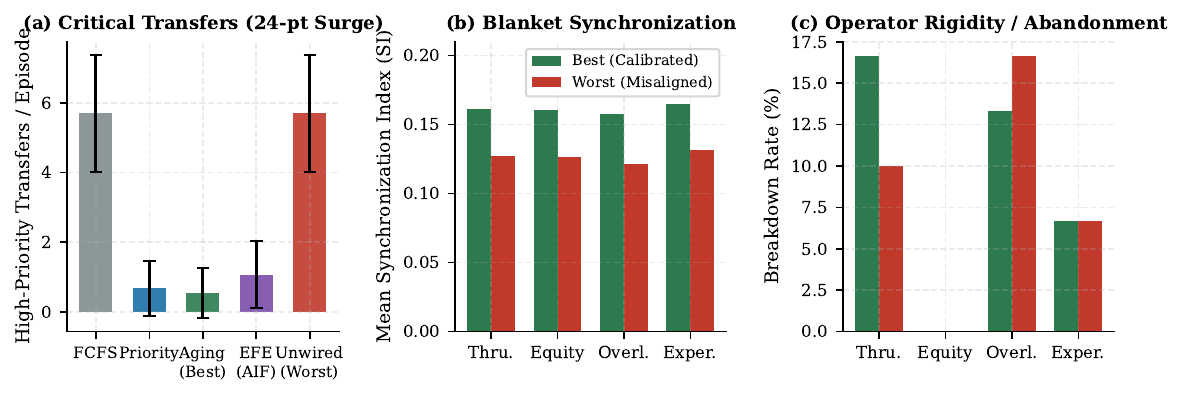}
\caption{\label{fig:bars}Controlled 30-seed Best vs.\ Worst contrast on the 24-patient ED surge: (a) High-priority transfers per episode across 5 policies; (b) mean Synchronization Index \(\text{SI}\) across clinician profiles; (c) clinician breakdown rate (\texttt{PRECISION\_RIGIDITY} + \texttt{TOOL\_ABANDONMENT}).}
\end{figure*}

\begin{table*}[tbph]
\caption{\label{tab:dau}30-seed DAU Active Inference comparison (\(T=200\), 24-patient surge, 2 rooms) between Calibrated \textbf{Artifact A} (\(A_{\text{noise}}=0.05\)) and Misaligned \textbf{Artifact B} (\(A_{\text{noise}}=0.24\)) across four parallel clinician profiles.}
\centering
\begin{tabular}{lcccccccc}
\toprule
 & Best & Worst & Best & Worst & Best & Worst & Best & Worst \\
Clinician Profile & EFE & EFE & \(\text{SI}\) & \(\text{SI}\) & Stress & Stress & \(\Delta H\) & \(\Delta H\) \\
\midrule
\textbf{Throughput} & \(-0.75\) & \(-1.07\) & \(0.161\) & \(0.127\) & \(4.8\%\) & \(11.3\%\) & \(1.000\) & \(0.875\) \\
\textbf{Equity} & \(-0.54\) & \(-0.93\) & \(0.160\) & \(0.126\) & \(6.9\%\) & \(19.7\%\) & \(1.044\) & \(0.921\) \\
\textbf{Overloaded} & \(-0.92\) & \(-1.34\) & \(0.157\) & \(0.121\) & \(5.1\%\) & \(9.7\%\) & \(0.934\) & \(0.796\) \\
\textbf{Experienced} & \(-0.37\) & \(-0.81\) & \(0.165\) & \(0.132\) & \(3.3\%\) & \(3.1\%\) & \(0.985\) & \(0.973\) \\
\bottomrule
\end{tabular}
\end{table*}

\subsection{Triadic Active Inference}
\label{sec:triadic}

Coupling these clinical episodes to the 10-state DAU triad reveals how artifact calibration cascades into operator cognition. Table~\ref{tab:dau} and Figures~\ref{fig:traj}--\ref{fig:bars} summarize the 30-seed comparison between Artifact A (Calibrated) and Artifact B (Misaligned).

Across all four profiles, switching from Artifact A to Artifact B produces four consistent signatures:
\begin{enumerate}
\item \textbf{Uniform Synchronization Collapse:} Mean \(\text{SI}\) drops by \(20.2\text{--}22.9\%\) across every clinician archetype (e.g., Overloaded: \(0.1574 \to 0.1214\); Throughput: \(0.1613 \to 0.1271\)).
\item \textbf{Degraded Decision Quality (EFE):} Mean clinician EFE drops sharply across all profiles (e.g., \textbf{Experienced}: \(-0.371 \to -0.814\); \textbf{Overloaded}: \(-0.922 \to -1.343\)), reflecting simultaneous loss of pragmatic goal attainment and epistemic certainty.
\item \textbf{Profile-Selective Stress Amplification:} Whereas \textbf{Experienced} clinicians maintain low stress (\(3.1\%\)) by rapidly triggering defensive overrides (median override time drops from \(t=5\) to \(t=2\)), \textbf{Equity} clinicians suffer a \(2.9\times\) surge in distress (\(6.9\% \to 19.7\%\)) and \textbf{Throughput} clinicians a \(2.4\times\) surge (\(4.8\% \to 11.3\%\)), while \textbf{Overloaded} clinicians experience both doubled stress (\(5.1\% \to 9.7\%\)) and elevated breakdown (\(16.7\%\)).
\item \textbf{Impaired Habits:} Policy entropy drop \(\Delta H = H(t_0) - H(t_{\text{end}})\) shrinks under Artifact B (most sharply for \textbf{Overloaded}: \(0.934 \to 0.796\)), indicating that noisy, opaque blankets prevent operators from converging onto stable, confident workflows.
\end{enumerate}

\begin{figure*}[t]
\centering
\includegraphics[width=\textwidth]{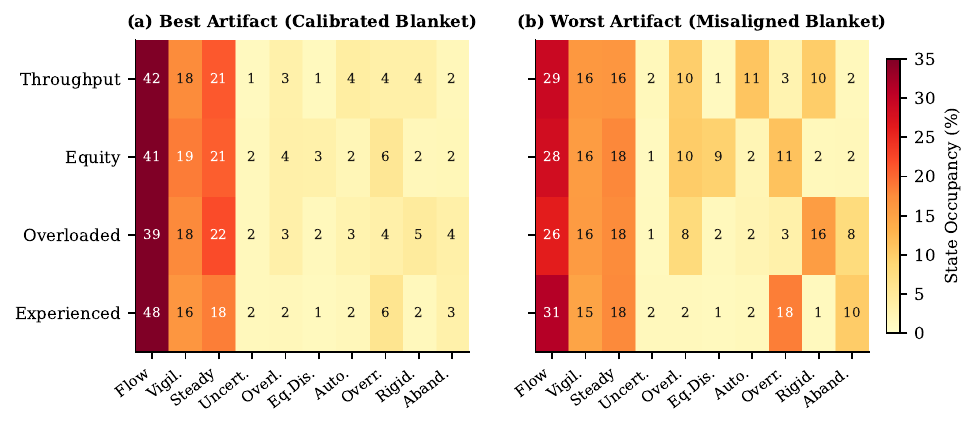}
\caption{\label{fig:heat}Side-by-side 10-state clinician occupancy heatmaps (\% of timesteps across 30 seeds, \(T=200\)). Misaligned Artifact B redistributes occupancy from calibrated flow states (0--2) into cognitive overload (4), equity distress (5), and rigidity (8).}
\end{figure*}

Figure~\ref{fig:heat} visualizes the full 10-state occupancy distributions across all 30 seeds, revealing the exact structural shift out of \texttt{CALIBRATED\_FLOW} / \texttt{FOCUSED\_VIGILANT} (states 0--1) and into \texttt{COGNITIVE\_OVERLOAD} (state 4), \texttt{EQUITY\_DISTRESS} (state 5), and \texttt{PRECISION\_RIGIDITY} (state 8).

\subsection{Generalizability: Parametric Blanket Noise Sweep}
\label{sec:sweep}

\begin{figure*}[t]
\centering
\includegraphics[width=\textwidth]{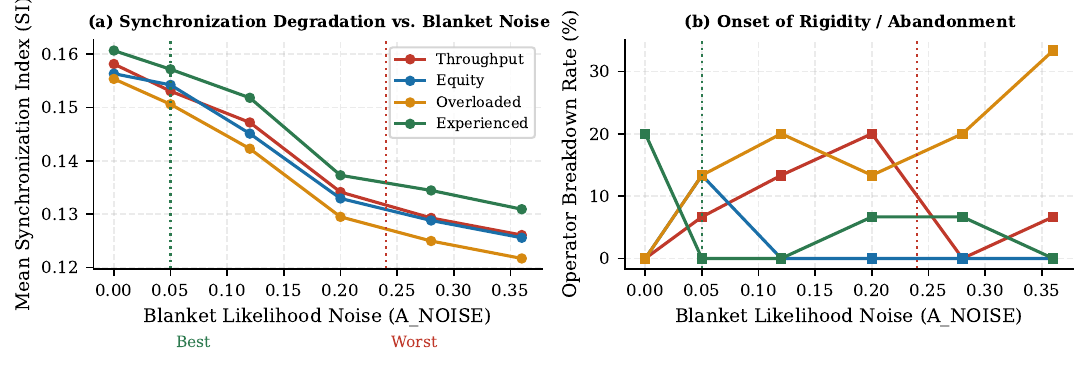}
\caption{\label{fig:sweep}Generalizability sweep over blanket likelihood noise \(A_{\text{noise}} \in [0.00, 0.36]\) (15 seeds/point, Bounded Aging held constant). Vertical dotted lines mark Artifact A (\(0.05\)) and Artifact B (\(0.24\)). (a) Strictly monotonic \(\text{SI}\) decay across all profiles; (b) sharp breakdown escalation in the vulnerable \textbf{Overloaded} profile.}
\end{figure*}

To verify that these findings reflect a \textbf{general computational law of interactive blankets}
, we swept blanket likelihood noise \(A_{\text{noise}} \in \{0.00, 0.05, 0.12, 0.20, 0.28, 0.36\}\) (with proportional opacity bias, \(15\) seeds per point, holding the underlying Bounded Aging scheduler fixed). Figure~\ref{fig:sweep} demonstrates two generalizable phenomena:
\begin{enumerate}
\item \textbf{Monotonic Synchronization Decay:} Mean \(\text{SI}\) decreases strictly monotonically with \(A_{\text{noise}}\) for all four profiles (\textbf{Throughput}: \(0.158 \to 0.126\); \textbf{Equity}: \(0.156 \to 0.126\); \textbf{Overloaded}: \(0.155 \to 0.122\); \textbf{Experienced}: \(0.161 \to 0.131\)).
\item \textbf{Thresholded Breakdown in Vulnerable Profiles:} While \textbf{Experienced} operators avoid breakdown through critical overrides, the \textbf{Overloaded} profile transitions from \(0.0\%\) breakdown at \(A_{\text{noise}} = 0.00\) to \(33.3\%\) breakdown at \(A_{\text{noise}} = 0.36\), confirming Possati's thesis that opaque interfaces selectively push low-precision, high-stress users into precision rigidity \cite{possati2026entropy}.
\end{enumerate}

\section{Discussion: Principles for Computational Interaction}
\label{sec:discussion}

Our triadic Active Inference study yields five generalizable principles for designing and auditing interactive decision-support artifacts:

\begin{enumerate}
\item \textbf{Encode Viability Sets via Preferences (\(C\)), Not Static Rules Alone:} Expressing clinical safety thresholds and starvation limits inside \(C\) allows Active Inference schedulers to trade off deadline urgency, fairness, and throughput transparently under surge conditions where static rules fail.
\item \textbf{Treat Markov Blanket Calibration as a First-Class Engineering Metric:} An unwired UI control or unrefreshed mode indicator injects likelihood noise \(A_{\text{noise}}\) into the shared Markov blanket, degrading \(\text{SI}\) by \(>20\%\) even before clinical metrics appear to diverge.
\item \textbf{Audit Across Heterogeneous User Phenotypes:} Evaluating against a single ``average user'' misses the boomerang effect in which high-literacy operators (\textbf{Experienced}) compensate via rapid overrides (\(t=2\)) while high-stress operators (\textbf{Overloaded}) silently collapse into precision rigidity.
\item \textbf{Instrument Artifacts with Self-Monitoring Entropy:} Tracking \(H(q_{\mathcal{A}}(s))\) provides an intrinsic early-warning signal when the artifact loses predictive grip on the clinical context, enabling graceful escalation to human judgment.
\item \textbf{Report Survivorship-Aware Telemetry:} Interactive dashboards must surface excluded outcomes (transfers per priority tier) alongside mean waiting times; otherwise, the outer Designer loop optimizes a biased proxy.
\end{enumerate}

\subsection{Limitations and Future Work}
\label{sec:limitations}

Our model relies on discrete 10-state POMDPs with hand-specified likelihood structures rather than likelihood matrices learned directly from empirical clinician telemetry (e.g., eye-tracking or clickstream logs). Furthermore, while our 29-artifact corpus grounds the scheduling algorithms and defect modes in real student code, the four clinician profiles are simulated phenotypes rather than human-subject deployments. Future work should fit per-operator \((\gamma, \theta)\) parameters from longitudinal clinical simulation logs via hierarchical Level-2 inference \cite{namjoshi2026active,possati2026design} and evaluate continuous-time active generalized filtering for preemptive triage.

\section{Conclusion}
\label{sec:conclusion}

We presented \textbf{ED--DAU}, a formal triadic Active Inference framework and open-source simulation toolkit for auditing interactive clinical scheduling artifacts. We used interlocked Designer, Artifact, and User Markov blankets. Grounded in an anonymized corpus of \(N = 29\) interactive ED simulators, our 30-seed experiments contrasting a calibrated Bounded Aging artifact against a misaligned unwired-FCFS artifact demonstrate that interface calibration and algorithmic viability are inseparable: blanket misalignment simultaneously multiplies critical patient transfers by \(10.8\times\), depresses bidirectional Synchronization Index by over \(20\%\) across all clinician profiles, and drives vulnerable operators into cognitive overload and precision rigidity. By making Markov blanket fidelity computationally inspectable, ED--DAU offers a transferable methodology for engineering safer, more transparent human--artifact interaction loops.

\section*{Acknowledgments}

We thank DTU students for their individual implementations and Luca M.\ Possati \cite{possati2026design} for the DAU code.\footnote{\url{https://github.com/DesignAInf/DAU-software-tool}}

\end{document}